\documentclass[aps,prl,twocolumn,superscriptaddress,nofootinbib,longbibliography]{revtex4-2}
\usepackage{amsmath,amssymb,bm,mathtools}
\usepackage{physics}
\usepackage{microtype}
\usepackage{graphicx}
\usepackage{amsthm}
\usepackage{slashed}
\usepackage{hyperref}
\usepackage{xcolor}
\usepackage{booktabs,array}
\usepackage{bbm}
\usepackage{dsfont}
\hypersetup{colorlinks=true,linkcolor=blue,citecolor=blue,urlcolor=blue}
\newcommand{\Q}{Q}\newcommand{\Qb}{\bar Q}
\newcommand{\Cc}{\mathcal C}\newcommand{\Hh}{\mathcal H}
\newcommand{\nrm}[1]{\lVert #1\rVert}
\newtheorem{lemma}{Lemma}

\begin{document}

\title{Bell-State Exchange in Quark-Pair Production at the Electron-Ion Collider}

\author{Sanskriti Agrawal and Raktim Abir}
\email{raktim.ph@amu.ac.in}
\affiliation{Department of Physics, Aligarh Muslim University, Aligarh 202002, India}

\date{December 18, 2026}

\begin{abstract}
Entanglement has been observed in top-antitop pairs, whose decays reveal their spins; lighter quarks hadronize, and their spin analyzers are poorly known. We find a node in quark-antiquark spin correlations in deep-inelastic scattering, at which the pair exchanges Bell states, and whose position needs no analyzer calibration. At Born level the transverse correlation changes sign at $Q^4+M^4=4\varepsilon Q^2M^2$ (pair mass $M$, photon polarization parameter $\varepsilon$), independent of quark mass, scattering angle and gluon density; for massless quarks the node is a separable state between entangled regions. At $\mathcal O(\alpha_s)$ the zero moves to $Q^4+M^4\simeq4\varepsilon Q^2M^2(1-3.8\,\alpha_s/\pi)$ for light quarks. One year of light-quark dijets at the highest luminosity of the Electron-Ion Collider, with analyzers calibrated in $e^+e^-$ annihilation, locates the node and resolves its radiative displacement at $4.5\sigma$ and at $5.36 \sigma $ after the third year.
\end{abstract}

\maketitle

Spin entanglement of top–antitop pairs has been observed at the LHC~\cite{ATLAS:2023fsd,CMS:2024pts}, bringing questions traditionally associated with quantum optics into collider physics~\cite{Afik:2020onf,Cheng:2025zaw}. The Electron-Ion Collider (EIC)~\cite{AbdulKhalek:2021gbh} will extend those ideas to lighter quarks within a deep-inelastic scattering framework. Here, the heavy-quark pairs come mainly from photon-gluon fusion, and a longitudinally polarized virtual photon leaves them in a maximally entangled spin state~\cite{Qi:2025onf}. Diffractive, exclusive and small-$x$ production and decoherence modify that state further~\cite{Fucilla:2025kit,Hatta:2025obw, Agrawal:2026zwa,Fucilla:2026mkg,Gao:2026ipb,Fucilla:2026cgd,Fucilla:2026oal}.

Experimentally reconstructing the spin state is more challenging. A charm or bottom quark hadronizes long before it can decay, so its spin survives only as a slight bias in how the hadrons of its jet arrange themselves about the jet axis. The Collins and interference fragmentation functions turn this bias into azimuthal harmonics~\cite{Collins:1992kk,Bianconi:1999cd}. Correlating the harmonics of the two jets then exposes the transverse spin correlations of the pair~\cite{Fucilla:2026zhy,Cheng:2025cuv}. Each measured correlation, however, is multiplied by $\kappa$, the product of the two analyzing powers, and for heavy quarks $\kappa$ has never been measured~\cite{Fucilla:2026zhy}. For pseudoscalar $D$ mesons, heavy-quark spin symmetry suggests a suppression by a power of $\Lambda_{\rm QCD}/m_c$. Until $\kappa$ is known, a measured harmonic says little about the spin state on its own.

Some features of the state can nevertheless be recognized without knowing $\kappa$. The difference harmonic $\langle\cos(\phi-\phi')\rangle$ measures how much more often the pair is found in the $\Psi^+$ configuration than in $\Psi^-$, and at leading order and fixed kinematics it takes the factorized form
\begin{equation}
\langle\cos(\phi-\phi')\rangle\ \propto\ \kappa\,\beta^2\sin^4\theta\,\bigl(4\varepsilon\alpha-1-\alpha^2\bigr),
\label{eq:main}
\end{equation}
with $\alpha=Q^2/M^2_{Q\bar Q}$ and $\varepsilon$ the familiar polarization parameter of the virtual photon. For fixed nonzero analyzing-power product of definite sign, the sign reversal is governed by the bracket alone. The harmonic changes sign at $\xi=1$, where
\begin{equation}
\xi\equiv\frac{1+\alpha^2}{4\varepsilon\alpha}
\label{eq:xi}
\end{equation}
is fixed in each event by the scattered lepton and the invariant mass of the pair. For typical $\varepsilon\simeq0.8$--$1$ the zero lies near $Q^2\approx M^2/3$, and at its mirror image $Q^2\approx3M^2$, in ordinary deep-inelastic kinematics. At this order the quark mass, the scattering angle, the gluon density and $\kappa$ do not enter the position of the zero. Because the sign is settled event by event, no integration over unobserved variables can move the zero. At leading soft order and fixed Born kinematics, soft radiation leaves the node in place. So does the linear polarization of the gluon, once the pair's transverse momentum is integrated over in azimuth; its kinematic recoil enters only as a power correction. Linearly polarized gluons split the node by an amount we give in closed form. At next-to-leading order the zero survives but moves; for light-quark dijets the shift, dominated by the one-loop amplitude, is $\delta\xi_\star\simeq-3.8\,\alpha_s/\pi$, which one year at the highest luminosity of the EIC can resolve. The same zero governs light-quark dijets, whose analyzing powers have been calibrated in $e^+e^-$ annihilation, so it can be tested with a known analyzer before charm analyzers are measured.

\textit{Spin state and measured harmonics.}
Consider $\gamma^*(q)+g(k)\to\Q(p)+\Qb(\bar p)$ with $q^2=-Q^2$ and, at leading order, $M^2=(p+\bar p)^2=\hat s$. In the rest frame of the pair we let the photon define the $\hat z$ axis. The quark then leaves with velocity $\beta$ at polar angle $\theta$, and the production plane is the $xz$ plane. Each spin is quantized along its own helicity axes, with $\hat y$ normal to the plane~\cite{Qi:2025onf}. The two-spin density matrix is $\rho=\frac{1}{4}(\mathds{1}\otimes\mathds{1}+B_i\sigma_i\otimes\mathds{1}+\bar B_j\mathds{1}\otimes\sigma_j+C_{ij}\sigma_i\otimes\sigma_j)$.

It is convenient to regard the amplitude for photon polarization $\lambda$ and gluon polarization $a$ as a $2\times2$ matrix in the two spin labels, $\mathfrak M_{\lambda a}=\sum_kc^{(k)}_{\lambda a}\sigma_k$. In these frames, and up to phases, the four matrices $\mathds{1},\sigma_z,\sigma_x,\sigma_y$, read as two-spin states, are the Bell states $\Phi^+,\Phi^-,\Psi^+,\Psi^-$. The coefficients $c^{(k)}$ therefore say directly how much of each Bell state a given photon and gluon produce. Reflection through the production plane sorts them into two families. The states built from $\sigma_x$ and $\sigma_z$ are even under the reflection and those built from $\mathds{1}$ and $\sigma_y$ are odd. The polarizations follow suit: $\mathfrak M_{xx}$, $\mathfrak M_{yy}$ and $\mathfrak M_{Lx}$ are even, $\mathfrak M_{xy}$ and $\mathfrak M_{yx}$ are odd, and $\mathfrak M_{Ly}$ vanishes. No amplitude mixes the two families. As the End Matter shows, this alone forces the transverse block $T=(C_{ij})_{i,j=x,y}$ of the azimuth-averaged ensemble to be diagonal. At leading order its entries are fixed by four Bell-sector weights $n_k$:
\begin{equation}
T_{xx}=\frac{n_x-n_y+n_0-n_z}{N},\quad T_{yy}=\frac{n_x-n_y-n_0+n_z}{N},
\label{eq:T}
\end{equation}
where $N=\sum_kn_k$.

A fragmentation analyzer measures exactly this transverse spin. At leading power it acts on each quark as $\frac{1}{2\pi}[\mathds{1}+\alpha_h\bm n(\phi)\cdot\bm\sigma_\perp]$, where $\phi$ is the azimuth of the analyzing hadron, or hadron pair, about the quark direction~\cite{Collins:1992kk,Bianconi:1999cd}. The two-jet angular distribution then contains the term $\kappa\,\bm n^{\rm T}T\bm n'$ with $\kappa=\alpha_h\bar\alpha_h$. Because $T$ is diagonal, only two harmonics survive:
\begin{align}
\langle\cos(\phi-\phi')\rangle&=\frac{\kappa}{2}\,\Hh,\qquad \Hh\equiv\frac{T_{xx}+T_{yy}}{2}=\frac{n_x-n_y}{N},\nonumber\\
\langle\cos(\phi+\phi')\rangle&=\frac{\kappa}{2}\,\Hh',\qquad \Hh'\equiv\frac{T_{xx}-T_{yy}}{2}=\frac{n_0-n_z}{N}.
\label{eq:harm}
\end{align}
The first isolates the population imbalance between the two  $\Psi$ Bell states and the second the $\Phi$ states. Conventions for the Collins angle may shift the two harmonics or interchange them, but nothing that follows depends on the choice. With common axes for the quark and the antiquark, as in $e^+e^-$ annihilation and Ref.~\cite{Fucilla:2026zhy}, $\Hh$ multiplies, up to sign, the familiar Collins modulation $\cos(\phi+\phi')$. The vanishing of $T_{xy}$ and $T_{yx}$ does not rest on the Born calculation. Under reflection through the production plane they change sign, so for unpolarized beams, after integration over the azimuth of the pair's transverse momentum, they vanish at every order in perturbation theory. The harmonics $\langle\sin(\phi\pm\phi')\rangle$ must therefore be zero, which gives a built-in check on acceptance and analyzer systematics.

\textit{The node.}
We carried out the trace algebra for arbitrary $\beta$, $z=\cos\theta$, $\alpha$ and photon polarization, and reconstructed the Bell weights exactly (End Matter and Ref.~\cite{SM}, which includes Refs.~\cite{Horodecki:1996qk,Horodecki:1995nsk,Hoeffding:1963jmn,Hou:2019efy,Cheng:2023qmz,Cheng:2024btk}). The $\Psi$ imbalance factorizes:
\begin{equation}
n_x-n_y=\frac{4\beta^2(1-z^2)^2}{(1-\beta^2z^2)^2(1+\alpha)^2}\,\bigl(4\varepsilon\alpha-1-\alpha^2\bigr).
\label{eq:imb}
\end{equation}
The factorization has a transparent origin. A longitudinal photon never produces $\Psi^-$: of the two $\Psi$ states it makes only $\Psi^+$, with a weight proportional to $4\varepsilon\alpha$. Transverse photons make both, with a net excess of $\Psi^-$ proportional to $1+\alpha^2$. The two contributions share the same dependence on mass and angle, $\beta^2(1-z^2)^2$, so their relative weight is fixed by $\alpha$ and $\varepsilon$ alone. The variable $\xi$ of Eq.~\eqref{eq:xi} is just the ratio of the two: the transverse $\Psi^-$ excess divided by the longitudinal $\Psi^+$ yield. Below $\xi=1$ the longitudinal photons prevail and $\Hh$ is positive; above it the transverse photons prevail and $\Hh$ is negative. Since the sign is fixed in every event separately, a sample binned in $\xi$ crosses zero at $\xi=1$ however it has been integrated, provided the acceptance is uniform in the lepton azimuth about the production plane or corrected for it.

\begin{figure*}[t]
\includegraphics[width=\textwidth]{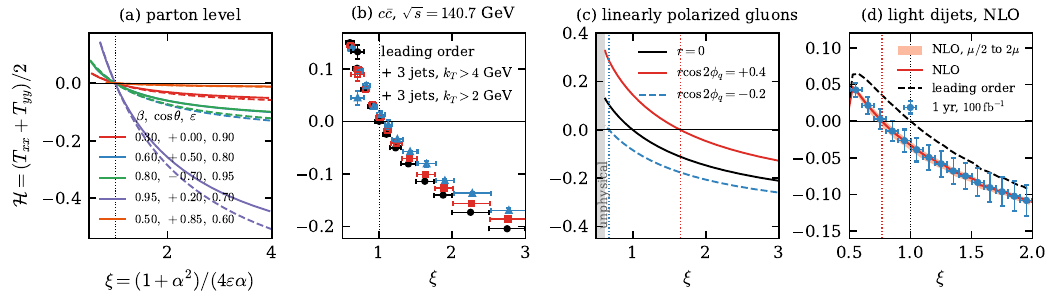}
\caption{(a) The $\Psi$-sector harmonic $\Hh=(T_{xx}+T_{yy})/2$ against $\xi$ at five kinematic points $(\beta,\cos\theta,\varepsilon)$, for $\alpha<1$ (solid) and $\alpha>1$ (dashed). All branches vanish at $\xi=1$. (b) $\Hh(\xi)$ for binned $ep\to e\,c\bar cX$ events at $\sqrt s=140.7$~GeV with $0.05<y<0.6$, $2<Q^2<80$~GeV$^2$, $M_{c\bar c}>2m_D$ and $p_T>2$~GeV. Filled points are leading order; open points include three-jet events at $\mathcal O(\alpha_s)$ with gluon transverse momentum above $k_T$. Horizontal bars show the bin widths and vertical bars the Monte Carlo uncertainties. (c) Linearly polarized gluons split the node; here $\beta=0.8$, $\cos\theta=0.3$, $\varepsilon=0.8$. The vertical lines mark Eq.~\eqref{eq:split}, and the shaded band $\xi<1/(2\varepsilon)$ is kinematically inaccessible. (d) Light-quark dijets at $10\times275$~GeV, $p_T>3$~GeV, Compton and charm counted as dilution: leading order (dashed) and next order (solid; band, $\mu$ varied by two; dotted line, $\xi_\star=0.765$), with statistical uncertainties for $100~\mathrm{fb}^{-1}$~\cite{SM}.}
\label{fig:node}
\end{figure*}

The variable $\xi$ is unchanged under $\alpha\to1/\alpha$, so the condition $\xi=1$ has two roots,
\begin{equation}
\alpha_\pm=2\varepsilon\pm\sqrt{4\varepsilon^2-1},\qquad \alpha_+\alpha_-=1,
\label{eq:alphastar}
\end{equation}
the upper one corresponding to $Q^2>M^2$. For $\varepsilon>1/2$, that is $y<0.73$, they are real and distinct, and the harmonic changes sign at each. The lower root moves from $0.27$ at $\varepsilon=1$ toward $1$ as $\varepsilon\to1/2$. At $\varepsilon=1/2$ the roots merge at $\alpha=1$, where $\xi$ reaches its smallest value $1/(2\varepsilon)$ and the harmonic touches zero without changing sign. At finite mass $\Hh$ itself is not symmetric under $\alpha\to1/\alpha$, so $\Hh(\xi)$ has two branches. Both vanish at $\xi=1$, and they coincide for relativistic quarks. Figure~\ref{fig:node}(a) shows both branches at five unrelated kinematic points. All curves share the zero at $\xi=1$, where they all pass through zero.

The independence from $\kappa$ concerns the position of the zero. In a bin of $\xi$ the measured harmonic is an average of $\kappa\,(1-\xi)F$ over events, with $F>0$ fixed by Eq.~\eqref{eq:imb}. Whatever the variation of $\kappa$ with the fragmentation and production variables, the zero stays at $\xi=1$. Its visibility requires the analyzer-weighted average $\langle\kappa F\rangle$ to stay away from zero near the node, which fails if the analyzing power changes sign across the sample or averages to zero there.

Spin correlations are known to vanish elsewhere, in diffractive production. There a transverse-photon dipole integral changes sign at a transverse momentum set by $Q^2$ and $m^2$~\cite{Fucilla:2025kit}. The Collins modulation also fades, approximately, along curves on which the dipole-model longitudinal and transverse amplitudes balance; their position depends on the scattering angle, the masses and the dipole model~\cite{Fucilla:2026zhy}. The node found here is the inclusive counterpart, but of a different kind: it belongs to photon-gluon fusion, it is exact at Born level, and its position depends on $\alpha$ and $\varepsilon$ and on nothing else. Its ingredients, the spin states produced by longitudinal and by transverse photons, are those of Ref.~\cite{Qi:2025onf}, whose transverse correlations we reproduce; the factorization of Eq.~\eqref{eq:imb} appears only once the two are weighted with $\varepsilon$.

For relativistic quarks the node also marks a separable state. In this limit $n_0$ and $n_z$ vanish, and the pair becomes a mixture of $\Psi^+$ and $\Psi^-$ with concurrence
\begin{equation}
\Cc=\frac{(1-z^2)\,|1+\alpha^2-4\varepsilon\alpha|}{(1+\alpha^2)(1+z^2)+4\varepsilon\alpha(1-z^2)}.
\label{eq:conc}
\end{equation}
The pair passes through a separable state at the node and is entangled on either side of it. At finite mass the azimuth-averaged state is real in the magic basis of Ref.~\cite{Wootters:1997id} and splits into the blocks $\{\Phi^+,\Psi^-\}$ and $\{\Phi^-,\Psi^+\}$, so its concurrence is $2\lambda_{\max}-1$ in closed form, with $\lambda_{\max}$ the largest eigenvalue of either block~\cite{SM}. The coherence that matters, between $\Phi^+$ and $\Psi^-$, is $-\beta\sqrt{1-\beta^2}\sin\theta\,\alpha(1+\alpha)$ in the normalization of Eq.~\eqref{eq:weights}, and the two branches of the node differ. On the upper root the pair remains entangled, with $\Cc_\star\simeq(1-\beta^2)K(\alpha,\theta)$ near the massless limit; on the lower root it is separable at central angles once $\beta\gtrsim0.8$, and entangled only near threshold or at forward angles. In the charm sample of Fig.~\ref{fig:node}(b) the lower branch carries $99.6\%$ of the rate at $\xi=1$, and the binned state on the node is separable. In photoproduction, where only transverse photons contribute, Eq.~\eqref{eq:conc} reduces to $\sin^2\theta/(1+\cos^2\theta)$, the angular factor familiar from $e^+e^-\to q\bar q$. Increasing the longitudinal contribution reduces the concurrence until it vanishes at the node~\eqref{eq:alphastar}.

Away from the node, the same harmonics bound the concurrence from below. The following lemma adapts the bound $\Cc\ge(\nrm{(C_{ij})}_* -1)/2$ on the full correlation matrix of Ref.~\cite{deVicente:2007ijj} to the case in which only transverse correlations are measured, and is tight there. The same optimum follows from the Legendre-transform construction of Refs.~\cite{Guhne:2007zz,Eisert:2007ny}; the End Matter gives a direct proof. Bounds from single-particle polarizations are given in Ref.~\cite{Liu:2026dzv}.
\begin{lemma}\label{lem}
For any two-qubit state, $\Cc\ge\max(0,\nrm T_*-1)$, where $\nrm T_*$ is the sum of the singular values of the transverse block. The bound is attained for every admissible $T$.
\end{lemma}
\noindent In the language of Eq.~\eqref{eq:harm} the lemma reads $\Cc\ge\max\bigl(0,\,2\max(|\Hh|,|\Hh'|)-1\bigr)$. Once the two harmonics are measured, no state compatible with them carries less entanglement than this.

\textit{What moves the node, and by how much.}
Three effects could move the node: soft gluons radiated in the collision, the transverse momentum and polarization of the incoming gluon, and hard radiation.

\emph{Soft radiation.} A soft gluon is emitted by the color current $\sum_ig_s\bm T_i\,p_i^\mu/(p_i\!\cdot\!k)$ of the colored legs~\cite{Catani:2000pi}. The current depends only on the color charges and momenta of the legs. It involves neither the spins nor the polarization of the photon, which carries no color. Photon-gluon fusion has a single color structure, $t^a_{s\bar s}$, so the emission factor is an ordinary number. It multiplies every spin amplitude alike and cancels when the state is normalized. At fixed Born kinematics and leading soft order the normalized spin state is therefore unchanged, and so is the node. The argument does not extend to finite recoil, subleading soft terms or virtual corrections, which are taken up below. The exact tree-level $\gamma^*g\to\Q\Qb g$ spin density matrix~\cite{SM} confirms the leading behavior: its trace distance from the Born state at the same pair kinematics falls at least linearly with the gluon energy. The decoherence of Ref.~\cite{Agrawal:2026zwa} arises from recoil and subleading soft terms, not from the leading eikonal factor.

\emph{Transverse momentum and linear polarization of the gluon.} A gluon with transverse momentum can also be linearly polarized. In transverse-momentum-dependent factorization it enters through the correlator $\frac12[\delta^{ij}f_1^g+(2\hat q^i\hat q^j-\delta^{ij})\,r\,f_1^g]$, with $r=q_\perp^2h_1^{\perp g}/(2M_p^2f_1^g)$ and $|r|\le1$~\cite{Mulders:2000sh,Boer:2010zf}. Here $\bm q_\perp$ is the transverse momentum of the pair. Computing the Bell weights separately for a gluon polarized in and normal to the production plane (End Matter), and weighting them with this correlator, gives
\begin{equation}
n_x-n_y\propto4\varepsilon\alpha-1-\alpha^2+2\alpha(1+2\varepsilon)\,r\cos2\phi_q.
\end{equation}
The prefactor depends on mass and angle exactly as in Eq.~\eqref{eq:imb}, and $\phi_q$ is the azimuth of $\bm q_\perp$ about the production plane. The new term averages to zero over $\phi_q$, so the integrated node stays at $\xi=1$. In bins of $\phi_q$ it moves to
\begin{equation}
\xi_\star(\phi_q)=1+\frac{1+2\varepsilon}{2\varepsilon}\,r\cos2\phi_q,
\label{eq:split}
\end{equation}
still independent of mass, angle and $\kappa$ [Fig.~\ref{fig:node}(c)]. Because $\xi\ge1/(2\varepsilon)$, the displaced zero is observable only while $\xi_\star\ge1/(2\varepsilon)$. A sufficiently negative $r\cos2\phi_q$ pushes it out of the physical region, through the point where the two roots merge, and the harmonic no longer changes sign within the physical region. Linear polarization can therefore move, merge or remove the accessible zero. The displacement can be large. In a large nucleus the Weizs\"acker--Williams distribution reaches the positivity bound $|r|=1$ when $Q_s\ll q_\perp\ll p_T$, the upper limit being set by the factorization itself, and falls away below $Q_s$~\cite{Metz:2011wb,Dominguez:2011br}. The node can then move by as much as $(1+2\varepsilon)/(2\varepsilon)\simeq1.6$ at $\varepsilon=0.8$. The same $r$ governs the unpolarized $\cos2\phi_q$ asymmetry~\cite{Boer:2010zf}. With matched bins in $x$ and $q_\perp$ and a common factorization scheme, Eq.~\eqref{eq:split} therefore predicts a spin observable from an unpolarized one, once the soft-gluon contribution to the $\cos2\phi_q$ asymmetry~\cite{Hatta:2020bgy} is subtracted.

\emph{Hard emission.} When a third jet is vetoed, soft and collinear radiation leave the node in place at leading power. Soft gluons factorize as described above. Collinear radiation from the incoming gluon is absorbed into its density, whose linear polarization averages away once $\phi_q$ is integrated, and collinear radiation inside a quark jet multiplies the transverse correlations by a factor that the analyzing power absorbs. Each singular contribution is therefore proportional to the Born harmonic at the measured kinematics and vanishes at the node. So do the infrared poles of the one-loop amplitude: with a single color structure they multiply every spin amplitude by the same number~\cite{Catani:1998bh}. The $\mathcal O(\alpha_s)$ displacement $\delta\xi_\star=-\mathcal N_1(1)/\mathcal N_0'(1)$, where $\mathcal N=\mathcal N_0+\mathcal N_1$ is the cross-section-weighted harmonic, is then infrared finite and independent of the subtraction scheme. Three-jet events, whose recoil loosens the link between the measured pair and the hard process, move the charm node in Born-plus-resolved-emission samples by a few percent [Fig.~\ref{fig:node}(b) and End Matter].

\emph{Next-to-leading order.} For massless quarks we completed the calculation in photon-gluon fusion. The one-loop amplitude of $eg\to eq\bar q$ was generated with MadLoop~\cite{Hirschi:2011pa,Alwall:2014hca} and projected onto the spin state. The real emission was computed exactly at tree level and clustered with the anti-$k_T$ algorithm~\cite{Cacciari:2008gp} in the $\gamma^*g$ frame, with a third jet above $4$~GeV vetoed~\cite{SM}. At fixed Born kinematics the virtual correction alone moves the node by $-(1.9$--$4.8)\,\alpha_s/\pi$ on the lower branch and by $+(0.3$--$1.3)\,\alpha_s/\pi$ on the upper, depending on $\theta$ and $\varepsilon$. The independence from the scattering angle therefore does not survive radiative corrections. With NNPDF4.0 parton densities~\cite{NNPDF:2021njg} and the light-dijet selection described below, the virtual and real contributions are $-2.9$ and $-0.8\,\alpha_s/\pi$. Quark-initiated channels, $\gamma^*q\to qq'\bar q'$, enter at the same order and add $-0.1\pm0.06\,\alpha_s/\pi$: their collinear part reproduces the Born harmonic, which vanishes at the node~\cite{SM}. In total $\delta\xi_\star=-(3.8\pm0.12)\,\alpha_s/\pi$ for jet radius $R=0.6$. The coefficient is stable against the parton densities and changes by $\mp0.5$ for $R=0.4$ and $0.8$~\cite{SM}. With $\alpha_s$ evaluated event by event at $\mu^2=Q^2+p_T^2$, the zero lies at $\xi_\star=0.765$, and varying $\mu$ by a factor of two moves it by $\pm0.04$. For charm, with the cuts of Fig.~\ref{fig:node}(b), $\xi$ computed from $M_{c\bar c}$ and the real emission integrated inclusively, the same calculation with massive quarks and the pole mass gives $\delta\xi_\star=-(1.45\pm0.20)\,\alpha_s/\pi$. The mass reduces the virtual part to $-1.5\,\alpha_s/\pi$. With anti-$k_T$ charm jets of $R=0.6$ defining $\xi$ the coefficient becomes $-(1.0\pm0.2)\,\alpha_s/\pi$. With $\alpha_s\simeq0.25$ the charm zero lies near $\xi_\star\simeq0.89$.

\textit{The node at the EIC.--}
To see how the node would appear at the EIC we computed $ep\to e\,c\bar cX$ at leading order in collinear factorization. The spin density matrices are summed with their cross-section weights, so every binned state is exact. We take $\sqrt s=140.7$~GeV ($18\times275$~GeV), $m_c=1.5$~GeV, one-loop $\alpha_s$ at $\mu^2=4m_c^2+Q^2$, and the leading-order gluon density $xg=A\,x^{-0.25}(1-x)^5$, with $A$ fixed by a momentum fraction of $0.42$. We require $0.05<y<0.6$, $2<Q^2<80$~GeV$^2$, a partonic pair mass $M_{c\bar c}>2m_D$, and $p_T>2$~GeV for the heavy quark relative to the photon axis in the pair frame. In data the mass cut acts on the reconstructed heavy-hadron pair, which smears $\xi$ (End Matter).

With these cuts the sample carries $1.45$~nb in $0.55<\xi<3$ [Fig.~\ref{fig:node}(b)]. Below the node, for $\xi<0.95$, it holds $381$~pb with $\Hh=+0.090$; above it, for $1.05<\xi<3$, it holds $991$~pb with $\Hh=-0.133$. Locating the zero requires no knowledge of $\kappa$. Establishing that the harmonic really changes sign is a matter of statistics, and the significance grows as $\kappa\sqrt{\epsilon_2\mathcal L}$. Here $\epsilon_2$ is the fraction of produced pairs in which both jets contain an analyzed hadron. With $\langle\cos(\phi-\phi')\rangle=\kappa\Hh/2$ and a per-event variance of $1/2$, Table~\ref{tab:req} lists the values of $\epsilon_2$ needed to establish each sign separately at $5\sigma$, together with the weaker requirement for a $5\sigma$ difference between the two sides. The side below the node, with the smaller cross section and the smaller harmonic, sets the stricter requirement.

\begin{table}[t]
\caption{Double-analyzer fraction $\epsilon_2$ needed to establish the positive and the negative sign of $\langle\cos(\phi-\phi')\rangle$, each at $5\sigma$, on the two sides of the node ($\xi<0.95$ and $\xi>1.05$). The value in parentheses is the requirement for a $5\sigma$ difference between the two sides. Sample of Fig.~\ref{fig:node}(b); $\kappa$ is the analyzing-power product and $\mathcal L$ the integrated luminosity. The last row gives, for light-quark dijets at next-to-leading order with $\kappa$ calibrated in $e^+e^-$, the statistical precision on the node position and the significance of each sign after one year ($100~\mathrm{fb}^{-1}$) at the highest EIC luminosity, $10\times275$~GeV~\cite{SM}.}
\label{tab:req}
\begin{ruledtabular}
\begin{tabular}{lccc}
$\mathcal L$ & $\kappa=0.05$ & $\kappa=0.1$ & $\kappa=0.2$\\
\hline
$100~\mathrm{fb}^{-1}$ & $6.4\times10^{-2}$ & $1.6\times10^{-2}$ & $4.0\times10^{-3}$\\
 & $(1.5\times10^{-2})$ & $(3.6\times10^{-3})$ & $(9.1\times10^{-4})$\\
$1~\mathrm{ab}^{-1}$ & $6.4\times10^{-3}$ & $1.6\times10^{-3}$ & $4.0\times10^{-4}$\\
 & $(1.5\times10^{-3})$ & $(3.6\times10^{-4})$ & $(9.1\times10^{-5})$\\
\hline
$u,d,s$ dijets & \multicolumn{3}{c}{$\sigma(\xi_\star)=0.034$; signs at $4.6\sigma$ and $12\sigma$}
\end{tabular}
\end{ruledtabular}
\end{table}

These requirements are experimentally challenging, and they depend on what serves as the analyzer. For charm, $D$-meson tagging leaves the double-analyzer fraction near the most optimistic entry of Table~\ref{tab:req} before efficiencies, with an analyzing power still to be measured (End Matter). The charm node therefore awaits a measurement of heavy-flavor analyzing powers; light-quark dijets can establish the node first.

\textit{Light-quark dijets.--}
The zero is not special to charm. In the massless limit of Eq.~\eqref{eq:conc}, $|\Hh|$ equals the concurrence, and the factor $4\varepsilon\alpha-1-\alpha^2$ fixes the Born zero at $\xi=1$ for every scattering angle; its displacement at $\mathcal O(\alpha_s)$ was given above. Two things change with light quarks. Compton scattering $\gamma^*q\to qg$ enters at the same order, but it produces no $\cos(\phi-\phi')$ at leading power, since a gluon jet has no Collins analyzer. It dilutes the harmonic in proportion to its share and leaves the zero in place. More importantly, light-quark analyzing powers are constrained by existing measurements. In $e^+e^-\to q\bar q$ the double ratio of unlike- to like-sign pion pairs measures the corresponding combination of analyzing powers, multiplied by the angular factor $\sin^2\theta/(1+\cos^2\theta)$ met below Eq.~\eqref{eq:conc}~\cite{Belle:2008fdv,BaBar:2013jdt}. The calibration is therefore made on the same spin correlation, in its photoproduction limit. The double ratio needs no decision about which jet holds the quark, because $\Hh$ is even in $z$. The EIC reaches its highest luminosity, $10^{34}$~cm$^{-2}$s$^{-1}$, with $10\times275$~GeV beams ($\sqrt s=104.9$~GeV), six times that at $18\times275$~GeV~\cite{CORE:2022rso}. There, with $0.05<y<0.6$, $5<Q^2<300$~GeV$^2$, $p_T>3$~GeV for both jets and NNPDF4.0 densities, light dijets give $2.1$~nb for $0.4<\xi<2$. Compton events and untagged charm pairs, counted as dilution, make up $70\%$ near the node. Charged pions with $z>0.15$ are weighted by the BaBar analyzing powers, and the zero is fitted with a free normalization, so its position does not depend on the analyzer calibration~\cite{SM}. One year at $100$~fb$^{-1}$ then locates the zero to $\pm0.034$, against $\pm0.039$ from the scale uncertainty of the prediction $\xi_\star=0.765$, and establishes the two signs at $4.6\sigma$ and $12\sigma$ [Fig.~\ref{fig:node}(d)]. The displacement from the Born position is resolved at $4.5\sigma$, statistical and scale uncertainties combined, and at $5.3\sigma$ after three years. With analyzing powers at $0.6$ of the BaBar value, one year still gives $3.4\sigma$. At $\sqrt s=140.7$~GeV, with $p_T>4$~GeV, three years give $3.0\sigma$ (Table~\ref{tab:req}). The estimate assumes that analyzing powers measured about the thrust axis carry over to jet axes, which hadron-in-jet Collins measurements at the EIC can check~\cite{Arratia:2020nxw}. Because the radiative displacement depends on the quark mass, $-3.8$ against $-1.45\,\alpha_s/\pi$, comparing the zero in light-quark and charm samples tests the mass dependence of the $\mathcal O(\alpha_s)$ corrections.

\textit{Outlook.--}
The node rests on a cancellation that occurs event by event, between longitudinal and transverse photons in the $\Psi$ sector. Its location is fixed by the lepton kinematics and the pair invariant mass alone; the quark mass, the gluon density and the fragmentation analyzers drop out. Light-quark dijets, with calibrated analyzers, can establish it first, and one year at the highest luminosity of the EIC locates it precisely enough to resolve its radiative displacement. The vanishing $\phi_q$-integrated $\sin(\phi\pm\phi')$ harmonics provide a parity check in the same data. Splitting the node by the azimuth of the pair's transverse momentum probes the linear polarization of gluons, from the proton to the saturated gluon fields of a large nucleus. At next-to-leading order the zero is displaced by a calculable amount, $\delta\xi_\star\simeq-3.8\,\alpha_s/\pi$ for light quarks and $-1.45\,\alpha_s/\pi$ for charm, so that its position tests the spin structure of the one-loop amplitude. A measurement of heavy-flavor analyzing powers, for instance in $e^+e^-\to c\bar c$ at Belle~II, would turn the charm node into a precision test as well.
\bibliographystyle{apsrev4-2}
\bibliography{ref}

\clearpage
\section*{End Matter}

\textit{Bell-sector weights.--}
After the common factor $4/[(1-\beta^2z^2)^2(1+\alpha)^2]$ is removed, the azimuth-averaged weights take a compact form:
\begin{align}
n_0&=(1-\beta^2)(1+\alpha)^2,\nonumber\\
n_x&=\beta^2(1-z^2)\bigl[z^2(1+\alpha^2)+4\varepsilon\alpha(1-z^2)\bigr],\nonumber\\
n_y&=\beta^2(1-z^2)(1+\alpha^2),\nonumber\\
n_z&=\beta^2(1-\beta^2)\bigl[(1+\alpha^2)z^4-2(1-\alpha)z^2+2\nonumber\\
&\qquad+4\varepsilon\alpha z^2(1-z^2)\bigr].
\label{eq:weights}
\end{align}
The terms in $\varepsilon$ come from longitudinal photons, which feed only $\Psi^+$ and $\Phi^-$. At $\alpha=0$, $N$ reproduces the photoproduction matrix element, and $T_{yy}$ the normal--normal correlation of Ref.~\cite{Qi:2025onf}.

For the two linear polarizations of the gluon, $a=x$ in the production plane and $a=y$ normal to it, normalized so that their average returns Eq.~\eqref{eq:weights}, the weights are
\begin{align}
n^{(x)}_0&=n^{(y)}_0=n_0,\qquad n^{(x)}_y=\beta^2(1-z^2)(1-\alpha)^2,\nonumber\\
n^{(x)}_x&=\beta^2(1-z^2)\bigl[z^2(1-\alpha)^2+8\varepsilon\alpha(1-z^2)\bigr],\nonumber\\
n^{(x)}_z&=\beta^2(1-\beta^2)\bigl\{[2-z^2(1-\alpha)]^2+8\varepsilon\alpha z^2(1-z^2)\bigr\},\nonumber\\
n^{(y)}_x&=\beta^2z^2(1-z^2)(1+\alpha)^2,\nonumber\\
n^{(y)}_y&=\beta^2(1-z^2)(1+\alpha)^2,\nonumber\\
n^{(y)}_z&=\beta^2(1-\beta^2)z^4(1+\alpha)^2.
\end{align}
Longitudinal photons couple only to the in-plane gluon. The two $\Psi$ imbalances, $\beta^2(1-z^2)^2[8\varepsilon\alpha-(1-\alpha)^2]$ for $a=x$ and $-\beta^2(1-z^2)^2(1+\alpha)^2$ for $a=y$, share the factor $\beta^2(1-z^2)^2$. Averaging them gives Eq.~\eqref{eq:imb}, and weighting them with $1\pm r\cos2\phi_q$ gives Eq.~\eqref{eq:split}. 

\textit{Why the transverse block is diagonal.--}
Under reflection through the production plane the spin components transform as an axial vector: $s_x\to-s_x$, $s_y\to s_y$, $s_z\to-s_z$. The correlations $C_{xy}$, $C_{yx}$, $C_{yz}$ and $C_{zy}$ are odd. For unpolarized beams, after azimuthal averaging, parity invariance makes them vanish to all orders. Lepton-helicity terms are odd under the reflection and can feed them only in the helicity difference. At leading order the structure is explicit. An even amplitude $X=a_x\sigma_x+a_z\sigma_z$ gives $C_{xx}=(|a_x|^2-|a_z|^2)/(|a_x|^2+|a_z|^2)$ and $C_{yy}=1$. An odd amplitude $X=a_0\mathbb 1+a_y\sigma_y$ gives $C_{xx}=(|a_0|^2-|a_y|^2)/(|a_0|^2+|a_y|^2)$ and $C_{yy}=-1$. In both cases the off-diagonal entries vanish for any complex coefficients. Interference within a sector feeds only $C_{xz}$ and $C_{zx}$, which transverse analyzers do not probe. Summing over polarizations gives Eq.~\eqref{eq:T}. Fixing the lepton-plane azimuth $\phi$ adds $\cos\phi$ and $\cos2\phi$ terms to the diagonal and $\sin\phi$, $\sin2\phi$ terms off it. The $\phi$-integrated node is unaffected.

\textit{Proof of the lemma.--}
A pure state of concurrence $c$ has correlation matrix $\mathrm{diag}(c,-c,1)$ up to local rotations. By Ky Fan's maximum principle~\cite{Fan:1951}, any $2\times2$ compression of it has $\nrm T_*\le1+c$. Applying this to the decomposition that realizes the concurrence~\cite{Wootters:1997id}, and using the convexity of the norm, gives $\nrm T_*\le1+\Cc$. The bound is attained by Bell-diagonal states. For singular values $1\ge s_1\ge s_2\ge0$, the state $\rho=\frac{1}{4}[\mathds{1}\otimes\mathds{1}+s_1\sigma_x\otimes\sigma_x+s_2\sigma_y\otimes\sigma_y+t_3\sigma_z\otimes\sigma_z]$ with $t_3=-\max(0,s_1+s_2-1)$ has eigenvalues $0$, $(1-s_1)/2$, $(1-s_2)/2$ and $(s_1+s_2)/2$ when $s_1+s_2>1$. Its concurrence is $2\lambda_{\max}-1=s_1+s_2-1$. For $s_1+s_2\le1$ the state with $t_3=0$ is separable. Local rotations then reproduce any orientation and sign pattern of $T$.

\textit{Real emission.--}
The eight tree diagrams of $\gamma^*g\to\Q\Qb g$ consist of six orderings of the photon and the two gluons along the quark line and two diagrams with the three-gluon vertex. They organize into $t^at^bA_1+t^bt^aA_2$, which combine with color weights $16/3$ and $-2/3$. Spins are quantized in the pair rest frame with the photon along $\hat z$. The photon polarizations are covariant, $\epsilon_L=(q+Q^2k/k\!\cdot\!q)/Q$ together with transverse vectors orthogonal to $q$ and $k$, and the gluon polarizations are physical. Each color-ordered amplitude satisfies the photon and gluon Ward identities to $10^{-14}$. As the gluon energy falls from $10^{-2}$ to $10^{-3}$ and $10^{-4}$ of its maximum, the largest trace distance between the normalized real-emission and Born states at the same pair kinematics falls as $8.7\times10^{-3}$, $8.7\times10^{-4}$ and $7.0\times10^{-5}$. Nodes are located by a quadratic fit in $\xi-1$ over $0.8<\xi<1.3$. The leading-order sample returns $1.002$, and the quoted errors come from independent Monte Carlo batches.

\textit{Resolution and mass bias.--}
Finite resolution in $\xi$ also displaces the apparent zero slightly, because the two sides of the node are not mirror images. In the sample of Fig.~\ref{fig:node}(b), a relative resolution of $10\%$ ($20\%$) moves the fitted node to $0.994$ ($0.973$). A common bias $M\to M(1+b)$ in the reconstructed pair mass matters more: to first order it moves the apparent zero by $\mp b\sqrt{4\varepsilon^2-1}/\varepsilon$ on the upper and lower branches, about $\mp1.6\,b$ at $\varepsilon=0.8$. Fitting the two branches separately cancels the bias in their mean and measures it in their difference.

\textit{Charm sample.--}
For the sample of Fig.~\ref{fig:node}(b), varying the gluon exponents between $0.15$ and $0.35$ at small $x$ and between $3$ and $7$ at large $x$ changes the cross section by about $20\%$, but $\Hh$ by less than $0.002$ in any bin. Because $\xi$ depends on $y$ through $\varepsilon$, QED radiation from the lepton, which affects a few percent of events [$(\alpha_{\rm em}/\pi)\ln(Q^2/m_e^2)\approx0.04$], must be unfolded or controlled by combining electron and hadronic reconstruction of $y$.

\textit{Three-jet events.--}
Three-jet events behave differently from soft and collinear radiation, because their recoil loosens the link between the measured pair and the underlying hard process. To estimate this effect we computed the exact tree-level $\gamma^*g\to c\bar cg$ spin density matrices with full color, including all eight diagrams and the three-gluon vertex. We checked them against the photon and gluon Ward identities and added the three-jet events to the leading-order sample at hadron level. A third jet is defined by the gluon transverse momentum $k_T$ relative to the $\gamma^*g$ axis, and both powers of $\alpha_s$ are evaluated at $\mu^2=4m_c^2+Q^2$. Gluons with $k_T>4$~GeV (2~GeV) make up $8\%$ ($32\%$) of the cross section near the node. They move it to $\xi=1.024\pm0.004$ ($1.037\pm0.012$) [Fig.~\ref{fig:node}(b)]. In these Born-plus-resolved-emission samples the shift is a few percent and grows with the three-jet fraction; the complete $\mathcal O(\alpha_s)$ correction for charm is given in the main text. Other channels with different spin structure, such as charm excitation and gluon splitting into $c\bar c$ in light-quark scattering, enter at relative order $\alpha_s$ and are not included. Recoil and the normal-spin flip of Ref.~\cite{Agrawal:2026zwa} add power corrections of order $\langle k_T^2\rangle/p_T^2$.

\textit{Charm analyzers.--}
A reconstructed $D$ meson tags the charm jet. It analyzes the quark spin only through the Collins effect, as an azimuthal asymmetry of the $D$ about an independently reconstructed jet axis~\cite{Fucilla:2026zhy}; its own decay carries no polarization. Reconstructing $D^0\to K^-\pi^+$ in both jets, with $f(c\to D^0)\simeq0.6$, yields a double-tag fraction near $5\times10^{-4}$ before efficiencies, and the unknown Collins analyzing power of charm then enters through $\kappa$. Hadron pairs inside the jet would analyze through interference fragmentation, again with an analyzing power still to be measured. With $D$-meson tagging alone the requirement is out of reach: the double-tag fraction is already near the most optimistic entry of Table~\ref{tab:req} before efficiencies, and the $D$-meson analyzing power is expected to be suppressed. Weakly decaying charmed baryons are analyzers of a different kind. $\Lambda_c^+\to\Lambda\rho^+$ has a branching fraction of $4.1\%$ and a decay asymmetry $\alpha_{\Lambda\rho}=-0.763$~\cite{BESIII:2022udq}, and $f(c\to\Lambda_c^+)\simeq0.08$~\cite{ZEUS:2013fws}. The decay asymmetry alone, however, does not fix how much of the charm-quark polarization survives into the baryon, which is reduced by feed-down from $\Sigma_c^{(*)}$ states~\cite{Falk:1993rf}. Moreover, too few $\Lambda_c$ pairs are produced in this sample at nominal luminosity.

\textit{Certification in photoproduction.--}
Entanglement certification may be more favorable in a different kinematic region. In charm photoproduction longitudinal photons are absent. Selecting $p_T>4$~GeV and $|\cos\theta^*|<0.5$ leaves $\sigma\simeq3.1$~nb with $\Hh=-0.70$ and $\Hh'=-0.04$. The lemma then guarantees $\Cc\ge0.41$, against a leading-order value of $0.54$~\cite{SM}. If $\kappa=0.1$ were known to better than about $6\%$, a $5\sigma$ certification at $100~\mathrm{fb}^{-1}$ would need $\epsilon_2\simeq4\times10^{-4}$. Resolved-photon processes, absent from this estimate, require separate treatment at photoproduction kinematics.

\textit{Statistics.--}
With full azimuthal coverage $\langle\cos^2(\phi-\phi')\rangle=1/2$, whatever the spin state. In regions $A$ ($\xi<0.95$; $381$~pb, $\Hh_A=+0.090$) and $B$ ($1.05<\xi<3$; $991$~pb, $\Hh_B=-0.133$), each sign is established at $5\sigma$ when $\kappa|\Hh_i|/2=5\,(2\epsilon_2\sigma_i\mathcal L)^{-1/2}$. The difference test uses $\kappa|\Hh_A-\Hh_B|/2=5\,[(2\epsilon_2\mathcal L)^{-1}(\sigma_A^{-1}+\sigma_B^{-1})]^{1/2}$.

\end{document}